\documentclass[11pt,a4paper]{article}
\usepackage[margin=25mm,top=24mm,bottom=24mm]{geometry}
\usepackage{fontspec}
\usepackage{amsmath,amssymb,amsthm}
\usepackage[unicode,hidelinks]{hyperref}
\hypersetup{pdftitle={Exponential decay of the entangled bias of three-player XOR games},pdfauthor={Yafei Zhao, Yuanyi Wang and Minyi Huang},pdfsubject={XOR repetition, entangled bias and sharp asymptotics for a family of XOR games on odd cycles}}
\newtheorem{thm}{Theorem}[section]
\newtheorem{lem}[thm]{Lemma}
\newtheorem{prop}[thm]{Proposition}
\newtheorem{cor}[thm]{Corollary}
\numberwithin{equation}{section}
\newcommand{\E}{\mathbb E}
\newcommand{\q}{\beta^*}
\newcommand{\qc}{\beta_{\mathrm{co}}^*}
\newcommand{\gl}[2]{{#2}_{\mathrm{glue}(#1)}}
\newcommand{\mx}[1]{\operatorname{MAX}(\ell_1^{#1})}
\title{\bfseries Exponential decay of the entangled bias\\of three-player XOR games}
\author{Yafei Zhao, Yuanyi Wang and Minyi Huang\thanks{Corresponding author.}}
\date{}

\begin{document}
\maketitle
\begin{abstract}
We prove that for every finite three-player XOR game \(G\) with \(\q(G)<1\), the entangled bias \(\q(G^{\oplus n})\) decays exponentially in \(n\). Perfect repetition fails even for a symmetric game with two questions per player and full support. These results answer a question of Palazuelos and Vidick on XOR repetition. For a family of uniformly sampled games \(G_m\) on odd cycles of length \(m\), we show that \(\q(G_m^{\oplus 2})=\q(G_m)=\cos(\pi/(2m))\). The classical and entangled exponential rates both equal \(1-\pi^2/(16m^2)+O(m^{-4})\) as \(m\to\infty\). A single three-qubit GHZ state suffices to attain the optimal entangled rate to first order in \(m^{-2}\), independently of the number of copies.
\end{abstract}

\noindent\textbf{Keywords.}
XOR games, entangled bias, parallel repetition, operator spaces.

\medskip
\noindent\textbf{2020 Mathematics Subject Classification.}
Primary 81P40; Secondary 81P45, 46L07.

\section{Introduction}

In 1964 Bell~\cite{bell} showed that certain quantum correlations admit no local hidden-variable model. The inequality of Clauser, Horne, Shimony and Holt~\cite{chsh} can be formulated as a two-player XOR game. In 2004 Cleve, Høyer, Toner and Watrous~\cite{chtw} studied the classical and entangled values of two-player XOR games.

In an XOR game \(G\), each player receives a question and, without communicating, returns a sign. The players win if their answers multiply to the target sign. The bias of a strategy is the probability of winning minus that of losing. We denote by \(\beta(G)\) the maximum bias over classical strategies and by \(\q(G)\) the supremum over strategies using finite-dimensional entanglement.

In the \(n\)-fold direct sum \(G^{\oplus n}\) (XOR repetition)~\cite{pv}, the referee draws \(n\) independent copies of \(G\). Each player receives the entire local string of questions and returns a single sign. The target is the product of the \(n\) target signs. Independent strategies attain biases arbitrarily close to \(\q(G)^n\). For two players, Cleve, Slofstra, Unger and Upadhyay~\cite{csuu} proved the identity
\[
 \q(G^{\oplus n})=\q(G)^n\qquad(n\ge1).
\]
This property is called \emph{perfect repetition}. In particular, \(\q(G)<1\) implies exponential decay.

For three players, Briët, Buhrman, Lee and Vidick~\cite{bblv} observed that the game associated with Mermin's inequality~\cite{mermin} satisfies
\[
 \beta(G)<1,\qquad \inf_{n\ge1}\beta(G^{\oplus n})>0.
\]
In this example \(\q(G)=1\), since the players can win with certainty using a shared entangled state.

Palazuelos and Vidick~\cite{pv} posed the following question in their 2016 survey (Problem~3.2).
\begin{quote}
\itshape
Does the entangled bias of tripartite XOR games obey a (perfect) parallel repetition theorem?
\end{quote}
\pagebreak[3]

For certain systems of linear forms, Bannink, Briët, Buhrman, Labib and Lee~\cite{bannink} bounded the entangled bias of the \(n\)-fold XOR repetition by the \(n\)-th power of a Gowers uniformity norm of the predicate. This implies exponential decay when that norm is less than one. In ordinary parallel repetition the players must win every coordinate. Braverman and Minzer~\cite{bm} proved exponential decay of this winning probability for classical \(k\)-player XOR games of value less than one. Their gluing argument also proves exponential decay of the classical bias under XOR repetition for binary games admitting a refutation, including the Levi--Civita game \(G_3\) below.

By the comparison theorem of Briët, Buhrman, Lee and Vidick~\cite{bblv}, this bound on the classical bias also implies exponential decay for strategies using Schmidt states. With unrestricted entanglement, however, the ratio of the entangled bias to the classical bias is unbounded even among three-player XOR games~\cite{pwpvj}.

We prove exponential decay of the entangled bias for every finite three-player XOR game with \(\q(G)<1\), and we show that perfect repetition fails. Both conclusions can be expressed in terms of the exponential rate
\begin{equation}\label{eq:rate}
 \rho(G)=\lim_{n\to\infty}\q(G^{\oplus n})^{1/n}
        =\sup_{n\ge1}\q(G^{\oplus n})^{1/n}.
\end{equation}
As shown in Section~\ref{sec:decay}, \(\q(G)\le\rho(G)\le1\). Exponential decay is equivalent to \(\rho(G)<1\), and perfect repetition is equivalent to \(\rho(G)=\q(G)\).

\medskip
\noindent\textbf{Theorem A (Theorem~\ref{thm:main}).}
\emph{For every finite three-player XOR game \(G\),}
\[
 \rho(G)<1\quad\Longleftrightarrow\quad\q(G)<1.
\]

There is no restriction on the joint distribution of the questions. Each player's measurement may depend on the entire local string, and the dimension of the shared state may grow with \(n\). For any number of players we obtain the same decay conclusion under the hypothesis that the commuting-operator bias is less than one.

The inequality \(\q(G)\le\rho(G)\) can be strict even when each player has only two questions. In Proposition~\ref{prop:example} we construct a symmetric game \(G_0\) with full support for which \(\beta(G_0)=\q(G_0)=2/3\). On two copies, each player answers \((-1)^{uu'}\) on receiving the pair of bits \((u,u')\). With this deterministic strategy we obtain
\[
 \beta(G_0^{\oplus2})>\q(G_0)^2.
\]

Conditioning on one draw shows that \(\q(G^{\oplus2})\le\q(G)\). The following games attain this upper bound.

\medskip
\noindent\textbf{Theorem B (Theorem~\ref{thm:reflection}).}
\emph{For an odd integer \(m\ge3\), let \(G_m\) have questions \(a,a+b,a+2b\) in \(\mathbb Z_m\) and target \((-1)^b\), where \(a\) and \(b\) are independent and uniform on \(\mathbb Z_m\) and \(\{0,1\}\), respectively. Then}
\[
 \q(G_m^{\oplus2})=\q(G_m)=\cos\frac{\pi}{2m},
 \qquad
 1-\rho(G_m)=\frac{\pi^2}{16m^2}+O(m^{-4})\quad(m\to\infty).
\]
\emph{For every \(n\ge1\), the players can attain bias \(\cos^{\lceil n/2\rceil}(\pi/(2m))\) in \(G_m^{\oplus n}\) using a single three-qubit Greenberger--Horne--Zeilinger (GHZ) state.}

Omitting the third player from \(G_m\) leaves the two-player odd cycle game, whose entangled bias is also \(\cos(\pi/(2m))\)~\cite{chtw}. On two copies the entangled bias is \(\cos^2(\pi/(2m))\) for two players~\cite{csuu} and \(\cos(\pi/(2m))\) for three. In the three-player game with \(\Pr(b=1)=p\), perfect repetition fails for every \(0<p<1\). In this range the one- and two-copy biases coincide precisely at \(p=1/2\) (Proposition~\ref{prop:biased}).

In the strategy of Theorem~B, each player sums the local measurement angles for disjoint pairs of copies and adds the one-copy angle if \(n\) is odd. Each player then measures one qubit at the resulting angle. The exponential rate \(\sqrt{\cos(\pi/(2m))}\) is within \(O(m^{-4})\) of the optimum over all joint measurements in arbitrary finite dimensions.

For both one and two copies of \(G_m\), the classical bias is \(1-1/m\), whereas the entangled bias differs from one by a term of order \(m^{-2}\). The classical and entangled exponential rates nevertheless agree up to \(O(m^{-4})\) (Corollary~\ref{cor:classical}). In the classical game, playing optimally on each pair independently falls strictly short of the optimal exponential rate.

We use the same gluing operation to obtain upper bounds on the exponential rates in Theorems~A and~B. In Section~\ref{sec:gluing} we illustrate it with the Bell experiment for \(G_3\). Conditional on the questions of a subset of players, we draw two independent samples of the remaining questions and the target sign. Following Dinur, Steurer and Vidick~\cite{dsv}, we use Haagerup's Cauchy--Schwarz inequality~\cite{haagerup} to place the observables for the two samples on separate tensor factors.

In Section~\ref{sec:decay} we combine the characterization of perfect strategies by Bene Watts and Helton~\cite{wh} with the strategy-refutation duality of Bene Watts, Harrow, Kanwar and Natarajan~\cite{whkn} to obtain a refutation whenever \(\q(G)<1\) and \(G\) has three players. By induction on its length we choose successive gluings that eliminate all players while retaining both target signs. The bias of the resulting game is strictly less than one and multiplies under XOR repetition.

In Section~\ref{sec:example} we construct the two-question example and prove Theorem~B. For \(G_m\), a single gluing over the middle player produces a four-player tensor with two different pairings of the endpoints of an edge. The pairings agree on the diagonal. This identity allows us to shift the spectrum of the random walk operator on the cycle and interpolate between the two norm estimates to determine the leading term of \(1-\rho(G_m)\).

\pagebreak[3]
\section{Gluing and the entangled bias}\label{sec:gluing}

In the Bell experiment for \(G_3\) in Theorem~B, the referee chooses a column uniformly at random. Alice, Bob and Charlie receive the respective measurement settings \(x,y,z\). Their outcomes in \(\{-1,1\}\) must have product \(s\).
\begin{equation}\label{eq:six}
 \begin{array}{c|rrrrrr}
  j          &0&1&2&3&4&5\\ \hline
  x          &0&0&1&2&2&1\\
  y          &0&1&1&0&2&2\\
  z          &0&2&1&1&2&0\\ \hline
  s          &+1&-1&+1&-1&+1&-1
 \end{array}
\end{equation}
The local relabelling \((x,y,z)\mapsto(x,y+1,z+2)\) modulo \(3\) maps the columns of \eqref{eq:six} to the six permutations of \(\mathbb Z_3\), with \(s\) equal to the sign of the permutation. Up to an overall sign, this is the Levi--Civita game in the order used by Braverman and Minzer~\cite[Appendix~A]{bm}.

The gluing construction below may associate both signs with the same question tuple. We therefore describe a finite \(k\)-player XOR game \(G\) by the joint law \(\mu\) of the questions \(x=(x_1,\ldots,x_k)\in X_1\times\cdots\times X_k\) and the target \(s\in\{-1,1\}\). Each \(X_i\) is finite, and player \(i\) receives only \(x_i\).

For \(k\ge1\), the classical and entangled biases of \(G\) are those of the tensor with entries \(\mu(x,+1)-\mu(x,-1)\)~\cite[Definitions~1 and~2]{bblv}. In terms of \(\mu\),
\begin{equation}\label{eq:bias}
 \begin{aligned}
  \beta(G)&=\max_{f_1,\ldots,f_k}\E_\mu\left[s\prod_{i=1}^k f_i(x_i)\right],\\
  \q(G)&=\sup_{\psi,A}\left|\E_\mu\left[s\left\langle\psi,
    \left(\bigotimes_{i=1}^k A_i(x_i)\right)\psi\right\rangle\right]\right|.
 \end{aligned}
\end{equation}
Here \(f_i\colon X_i\to\{-1,1\}\) are deterministic response functions. In the second line, \(\psi\) is a unit vector in \(\bigotimes_i H_i\), where the \(H_i\) are arbitrary finite-dimensional complex Hilbert spaces, and \(A_i(x_i)\) is a self-adjoint contraction on \(H_i\). Inner products are linear in the second variable. Pure states suffice by linearity in the density matrix, and reversing one player's answers accounts for the absolute value. A self-adjoint contraction \(A\) corresponds to a two-outcome measurement with effects \(P_\pm=(I\pm A)/2\), and conversely \(A=P_+-P_-\). As shown in Section~\ref{sec:decay}, one may equivalently use self-adjoint unitaries. For \(k=0\) only the target sign remains, and we set \(\q(G)=|\E_\mu[s]|\).

For a nonempty set \(I\) of players with complement \(J\), the game \(\gl{I}{G}\) is obtained by \emph{gluing} over \(I\) as in the scalar estimate of Braverman and Minzer~\cite[Lemma~3.1]{bm}. The referee draws \(u=x_I\) from its marginal law and then draws \((v,s)\) and \((v',s')\) independently from the conditional law of \((x_J,s)\) given \(x_I=u\). The \(2|J|\) players receive the individual components of \((v,v')\), and the target is \(ss'\). When \(J=\varnothing\), the two signs are sampled conditionally on the full question tuple.

Gluing over Bob in \eqref{eq:six} produces four players with questions \(x,z,x',z'\). Conditional on \(y=0\), for instance, each draw independently selects column \(0\) or \(3\) with equal probability. For deterministic responses \(f,g,h\), the Cauchy--Schwarz inequality and conditional independence imply
\begin{align*}
 \bigl|\E[s f(x)g(y)h(z)]\bigr|^2
 &\le \E_y\bigl[\E[s f(x)h(z)\mid y]^2\bigr]\\
 &=\E[ss'f(x)h(z)f(x')h(z')].
\end{align*}
For entangled strategies, squaring \(\E[s(A_1(x)\otimes A_3(z))\mid y]\) introduces products \(A_1(x)A_1(x')\) of operators that need not commute. In the glued game, \(x\) and \(x'\) are questions to distinct players, so the corresponding observables must act on separate tensor factors.

\begin{lem}\label{lem:glue}
For every finite XOR game \(G\) and every nonempty set \(I\) of its players,
\begin{equation}\label{eq:glue}
 \q(G^{\oplus n})^2\le \q\bigl((\gl{I}{G})^{\oplus n}\bigr)
 \qquad(n\ge1).
\end{equation}
\end{lem}

\begin{proof}
Conditional on the question strings of the players in \(I\), the remaining questions and targets are independent across coordinates. In the two conditional samples the new target is \((\prod_j s_j)(\prod_j s'_j)=\prod_j(s_js'_j)\). Thus \(\gl{I}{(G^{\oplus n})}\) has the law of \((\gl{I}{G})^{\oplus n}\) after grouping questions by player. It suffices to prove the one-copy inequality and apply it to \(G^{\oplus n}\), allowing arbitrary measurements on entire strings.

For an entangled strategy in \eqref{eq:bias}, let \(K=\bigotimes_{i\in I}H_i\), \(L=\bigotimes_{j\in J}H_j\) and
\[
 A_u=\bigotimes_{i\in I} A_i(u_i),\qquad
 B_v=\bigotimes_{j\in J} A_j(v_j),\qquad
 D_u=\E[sB_v\mid x_I=u].
\]
For \(J=\varnothing\) we take \(L=\mathbb C\) and \(B_v=I_{\mathbb C}\). For the given observables, the absolute bias is bounded by the operator norm of the Bell operator \(\sum_u p_u A_u\otimes D_u\), where \(p_u=\Pr(x_I=u)\) and the sum runs over \(p_u>0\). By Haagerup's Cauchy--Schwarz inequality~\cite[Lemma~2.4]{haagerup} applied to \(\sqrt{p_u}A_u\) on \(K\) and \(\sqrt{p_u}\,\overline{D_u}\) on \(\overline L\),
\begin{align*}
 \left\|\sum_u p_u A_u\otimes D_u\right\|^2
 &\le \left\|\sum_u p_u A_u\otimes\overline{A_u}\right\|
      \left\|\sum_u p_u D_u\otimes\overline{D_u}\right\|\\
 &\le \left\|\sum_u p_u D_u\otimes\overline{D_u}\right\|
  = \left\|\E\bigl[ss' B_v\otimes\overline{B_{v'}}\bigr]\right\|.
\end{align*}
Here the bar denotes the induced operator on the conjugate Hilbert space, and interchanging the two tensor factors leaves the norm unchanged. The first factor is at most one since each \(A_u\) is a contraction. The equality follows from conditional independence given \(u\).

The last operator is the self-adjoint Bell operator of the glued game for the observables \(A_j(v_j)\) and \(\overline{A_j(v'_j)}\) on separate factors \(H_j\) and \(\overline{H_j}\), \(j\in J\). Its norm is the supremum of the absolute values of its expectations in unit vectors, hence at most \(\q(\gl{I}{G})\). For \(J=\varnothing\) the norm is simply \(|\E[ss']|\). Taking the supremum over the original strategies proves \eqref{eq:glue}.
\end{proof}

\section{Exponential decay}\label{sec:decay}

For a game \(G\) without players, independence of the target signs implies \(\q(G^{\oplus n})=|\E_\mu[s]|^n\). By Lemma~\ref{lem:glue} it suffices to reach such a game with both signs present. Gluing over one of three players produces four, so the number of players need not decrease.

A \emph{clause}~\cite[Definition~3]{whkn} is a pair \((x,s)\) in the support of \(\mu\). A \emph{refutation} is a finite list of clauses \(c_j=(x_{1,j},\ldots,x_{k,j},s_j)\), \(0\le j<N\), with repetitions allowed, such that \(\prod_j s_j=-1\) and every word \(x_{i,0}\cdots x_{i,N-1}\) reduces to the empty word by deleting adjacent equal letters.

In \eqref{eq:six} the six columns in the indicated order form a refutation. For instance, Charlie's word reduces as
\[
 0\,2\,1\,1\,2\,0\ \longrightarrow\ 0\,2\,2\,0\ \longrightarrow\ 0\,0\ \longrightarrow\ \varepsilon .
\]
Here \(\varepsilon\) denotes the empty word.

In the commuting-operator model~\cite{wh}, the observables act on a common, possibly infinite-dimensional Hilbert space. Observables of distinct players commute. The commuting-operator bias \(\qc(G)\) is defined by the second line of \eqref{eq:bias} with \(\prod_{i=1}^k A_i(x_i)\) in place of the tensor product. For \(k\ge1\),
\[
 0\le\beta(G)\le\q(G)\le\qc(G)\le1.
\]
In both models it suffices to consider self-adjoint unitaries. Let \(E_A\) be the spectral measure of a self-adjoint contraction \(A\). By the spectral theorem~\cite[Theorem~5.1]{schmudgen} and Fubini's theorem,
\[
 A=\frac12\int_{-1}^1\bigl(2E_A([t,1])-I\bigr)\,dt
\]
in the weak operator topology. Each \(2E_A([t,1])-I\) is a self-adjoint unitary. Spectral projections of commuting self-adjoint operators commute~\cite[Corollary~5.6]{schmudgen}. By multilinearity, averaging independently over the thresholds for the different observables preserves every correlation.

The word condition is equivalent to the operator identity in~\cite[Definition~13]{whkn}. Indeed, observables of distinct players commute, so the product can be grouped by player. Adjacent equal letters cancel since each observable squares to \(I\). Conversely, if a player's word has a nonempty reduced form, it acts nontrivially in the left regular representation of the free product of copies of \(\mathbb Z/2\mathbb Z\) indexed by that player's questions. Taking the other players' observables to be the identity then violates the operator identity.

For \(k\ge1\), the commuting-operator value satisfies \(\omega_{\mathrm{co}}^*(G)=(1+\qc(G))/2\). Whether it equals one depends only on the support of \(\mu\). Indeed, on a finite support the average loss tends to zero if and only if the loss tends to zero on each clause. We may therefore use the uniform law on the support when testing whether \(\qc(G)=1\).

The passage from a refutation to a finite sequence of gluings is the binary case of the construction of Braverman and Minzer~\cite[Lemma~3.4]{bm}. Indeed, a refutation becomes an ordered contradiction in their sense~\cite[Definition~2.2]{bm} upon assigning the exponent \((-1)^j\) to position \(j\). Each cancelling pair encloses an even number of positions, so the exponents are opposite, and inversion leaves the target signs unchanged. We give a direct proof by induction on the length of the refutation.

\begin{lem}\label{lem:finite}
For every finite XOR game \(G\) with at least one player and \(\qc(G)<1\), there is a finite sequence of games
\[
 G=G^{(0)},G^{(1)},\ldots,G^{(T)}
\]
such that each \(G^{(j+1)}\) is obtained from \(G^{(j)}\) by gluing over a nonempty set of players. The final game \(G^{(T)}\) has no players and assigns positive probability to both target signs.
\end{lem}

\begin{proof}
If a question tuple occurs with both signs, the two corresponding clauses form a refutation. Otherwise, by the strategy-refutation duality of Bene Watts, Harrow, Kanwar and Natarajan~\cite[Theorem~5]{whkn} applied to the uniform law on the support, \(\qc(G)<1\) implies the existence of a refutation.

Let \(c_0,\ldots,c_{N-1}\) be a refutation. For a noncrossing perfect matching of the positions, let \(a\) send each position to the left endpoint of its pair. We glue over the set \(I\) of all players whose words satisfy \(w=w\circ a\), choosing the matching so that \(I\ne\varnothing\). At position \(j\), the clauses \(c_j\) and \(c_{a(j)}\) agree on \(I\), so sampling them in this order has positive probability. Each remaining word \(w\) produces two words, \(w\) and \(w\circ a\). The latter cancels along the matching, starting with the innermost pairs. The new list is again a refutation since
\[
 \prod_{j=0}^{N-1}s_js_{a(j)}=\prod_{j=0}^{N-1}s_j=-1,
\]
where each left endpoint occurs twice among the \(a(j)\).

We prove by induction on \(N\) that these operations eliminate any finite family of words of the same positive length \(N\) that reduce to the empty word. If the first \(d\) letters of each word form a reduced word, we can moreover choose every map \(a\) to fix the first \(d\) positions. For \(N=2\) the only matching eliminates every word, and its map fixes position \(0\).

For \(N>2\), let \(j(w)\) be the least \(j\geq1\) such that \(w_{j-1}=w_j\), and let \(j\) be the largest of these indices. In the words with \(j(w)=j\), we temporarily delete the pair at positions \(j-1,j\). This pair can always be cancelled first, since disjoint deletions commute and either deletion in a triple of equal letters leaves the same letter. The shorter words have reduced prefixes of length \(j-1\). By induction we can eliminate them using maps that fix the first \(j-1\) positions.

Reinserting \((j-1,j)\) into each matching preserves noncrossing. We apply the resulting gluings to the full list of \(N\) clauses. In the chosen group the reinserted letters remain equal, and deleting them commutes with \(w\mapsto w\circ a\). Thus a word in this group is eliminated exactly when its shorter word is, so each gluing removes at least one player and the sequence eliminates the whole group, including its copies.

Each extended map fixes the first \(j\) positions. Every other surviving word and its copies therefore retain their earlier first adjacent repetition. The maximum of \(j(w)\) strictly decreases after each group is eliminated, so the process terminates. Since a reduced prefix of length \(d\) implies \(j(w)\ge d\), the first \(d\) positions remain fixed throughout.

The final refutation contains a negative sign. Sampling the same clause twice in the last gluing also produces a positive sign with positive probability.
\end{proof}

For example, in \eqref{eq:six} the first adjacent repetitions in Alice's, Bob's and Charlie's words end at positions \(1,2,3\), respectively. Charlie's cancellations above correspond to the pairs \((0,5),(1,4),(2,3)\). Gluing over Charlie leaves Alice's and Bob's words and the copies \(001100\) and \(011110\), so the largest index drops from \(3\) to \(2\).

For any finite XOR game \(G\) with at least one player, the sequence of entangled biases is supermultiplicative. Indeed, playing independently on two blocks of \(n\) and \(\ell\) copies and multiplying each player's two answers multiplies the biases. Taking suprema, we obtain
\[
 \q(G^{\oplus(n+\ell)})\ge\q(G^{\oplus n})\,\q(G^{\oplus\ell}).
\]
Conditioning on the last draw in a strategy for \(n+1\) copies leaves a strategy for \(n\) copies. Each player's last question is now a fixed parameter, and one player can absorb the fixed target sign by reversing all answers if necessary. Thus the biases are nonincreasing, and
\begin{equation}\label{eq:elementary}
 \q(G)^n\le\q(G^{\oplus n})\le\q(G)\qquad(n\ge1).
\end{equation}
If \(\q(G)=0\), all these biases vanish. Otherwise \(-\log\q(G^{\oplus n})\) is subadditive in \(n\), so \eqref{eq:rate} follows from Fekete's lemma~\cite{fekete}. Thus \(\rho(G)\) is the least \(r\ge0\) for which \(\q(G^{\oplus n})\le r^n\) for all \(n\). In particular \(\rho(G)=\q(G)\) if and only if the lower bound in \eqref{eq:elementary} is attained for every \(n\).

Only the reduction to the commuting-operator hypothesis in the following theorem requires three players.

\begin{thm}\label{thm:main}
Let \(G\) be a finite three-player XOR game with an arbitrary joint distribution of the questions. In \(G^{\oplus n}\), each player's measurement may depend on the entire local question string, and the dimension of the shared state may grow with \(n\). Then
\[
 \rho(G)<1\quad\Longleftrightarrow\quad\q(G)<1.
\]
More precisely, if \(\q(G)<1\), then there exists a constant \(0\le r=r(G)<1\) such that
\begin{equation}\label{eq:decay}
 \q(G^{\oplus n})\le r^n\qquad(n\ge1).
\end{equation}
More generally, \eqref{eq:decay} holds for every finite \(k\)-player XOR game with \(k\ge1\) and \(\qc(G)<1\).
\end{thm}

\begin{proof}
Suppose first that \(G\) has three players and \(\qc(G)=1\). No question tuple can occur with both signs. Under the uniform law on the support the commuting-operator winning probability still has supremum one. By Bene Watts and Helton~\cite[Theorem~2.7]{wh}, there is a perfect tensor-product strategy on three qubits. It wins on every clause, so \(\q(G)=1\) for the original law.

Now suppose that \(\qc(G)<1\) for any number of players. For the sequence in Lemma~\ref{lem:finite}, let \(\tau=|\E_{G^{(T)}}[s]|\). Both signs have positive probability, so \(\tau<1\). The same sequence works for every \(n\) by \eqref{eq:glue}, whence
\[
 \q(G^{\oplus n})^{2^T}
 \le \q\bigl((G^{(T)})^{\oplus n}\bigr)
 =\tau^n .
\]
Thus \(r=\tau^{1/2^T}\) satisfies \eqref{eq:decay}. The converse in the three-player assertion follows from \(\q(G)\le\rho(G)\) in \eqref{eq:rate}.
\end{proof}

\section{Failure of perfect repetition and sharp asymptotics}\label{sec:example}

\subsection{Two questions per player}

If one player has only one possible question, another player can hold that player's share of the state and multiply their answers. Conversely, the player with the fixed question can always answer \(+1\). This reduction to two players preserves the entangled bias under every XOR repetition, so perfect repetition follows from the two-player theorem of Cleve, Slofstra, Unger and Upadhyay~\cite{csuu}.

\begin{prop}\label{prop:example}
There exists a three-player XOR game \(G_0\), invariant under permutations of the players, with two questions per player, uniform one-player marginals and full support, such that
\[
 \beta(G_0)=\q(G_0)=\frac23,\qquad
 \q(G_0^{\oplus2})\ge\beta(G_0^{\oplus2})>\q(G_0)^2.
\]
A deterministic strategy on two copies outperforms independent optimal entangled play.
\end{prop}

\begin{proof}
In lexicographic order on \(\{0,1\}^3\), let
\[
 b=(5,-1,-1,2,-1,2,2,4)^{\mathsf T}.
\]
The question triple \(t\) has probability \(|b_t|/18\) and target sign \(\operatorname{sgn}(b_t)\). The coefficients depend only on the Hamming weight of \(t\). They are nonzero, and the absolute values over the four triples with first bit zero sum to nine.

By the spectral theorem argument in Section~\ref{sec:decay}, we may take both observables of each player to be self-adjoint unitaries. The bound of Werner and Wolf~\cite{ww} for full correlations then takes the form
\[
 18\q(G_0)\le\max_{|x|=|y|=|z|=1}|P(x,y,z)|,\qquad
 P(x,y,z)=5-(x+y+z)+2(xy+yz+zx)+4xyz.
\]

For \(x=e^{\mathrm i(u+v)}\) and \(y=e^{\mathrm i(u-v)}\), the polynomial \(P\) is affine in \(\cos v\) with coefficient \(2e^{\mathrm i u}(2z-1)\ne0\). Its squared modulus is strictly convex in \(\cos v\). At a maximum, \(\cos v=\pm1\), hence \(x=y\). Applying the same argument to \(y,z\) shows that \(x=y=z=w\). For \(a=\operatorname{Re}w\),
\[
 144-|5-3w+6w^2+4w^3|^2
 =2(1-a)(80a^2+116a+47).
\]
The quadratic factor has discriminant \(116^2-4\cdot80\cdot47=-1584<0\) and positive leading coefficient, so the right-hand side is nonnegative. All players answering \(+1\) attain bias \(12/18\).

For two copies, a player receiving the pair of bits \((u,u')\) answers \((-1)^{uu'}\). For question triples \(t,t'\in\{0,1\}^3\), the product of the answers is the entry \(H_{t,t'}=(-1)^{t\cdot t'}\) of the Walsh--Hadamard matrix \(H\). The coordinates of \(Hb\) are
\[
 Hb=(12,-2,-2,8,-2,8,8,10)^{\mathsf T},
\]
and
\[
\begin{aligned}
 b^{\mathsf T}Hb
 &=5\cdot12+(-1)(-2)+(-1)(-2)+2\cdot8\\
 &\quad+(-1)(-2)+2\cdot8+2\cdot8+4\cdot10
 =154.
\end{aligned}
\]
The bias of this strategy is \(154/18^2=77/162\). Since \((2/3)^2=4/9=72/162\),
\[
 \beta(G_0^{\oplus2})\ge\frac{77}{162}>\q(G_0)^2.
\]
\end{proof}

\subsection{A family of games on odd cycles}\label{subsec:cycles}

For odd \(m\ge3\) and \(0\le p\le1\), let \(G_{m,p}\) be the three-player XOR game in which \(a\) is uniform on \(\mathbb Z_m\) and \(b\) is an independent Bernoulli random variable with \(\Pr(b=1)=p\). The questions and target are
\[
 (x,y,z)=(a,a+b,a+2b),\qquad s=(-1)^b.
\]

\begin{lem}\label{lem:simulation}
For odd \(m\ge3\), \(0\le p\le1\) and \(n\ge1\), let \(p_n=\bigl(1-(1-2p)^n\bigr)/2\). Using shared randomness, the players in \(G_{m,p_n}\) can locally simulate \(G_{m,p}^{\oplus n}\) while preserving the target sign. In particular,
\[
 \beta(G_{m,p}^{\oplus n})\le\beta(G_{m,p_n}),\qquad
 \q(G_{m,p}^{\oplus n})\le\q(G_{m,p_n}).
\]
\end{lem}

\begin{proof}
Let \(B=(B_1,\ldots,B_n)\) have independent Bernoulli coordinates with parameter \(p\), and let \(D=B_1\oplus\cdots\oplus B_n\). Since \(\E[(-1)^D]=(1-2p)^n\), we have \(\Pr(D=1)=p_n\).

In \(G_{m,p_n}\), player \(t\in\{0,1,2\}\) receives \(x_t=a+tD\), where \(a\) is uniform on \(\mathbb Z_m\) and independent of \(D\). Using shared randomness independent of \((a,D)\), the players sample three independent vectors \(C_0,C_1,U\). The vector \(U\) is uniform on \(\mathbb Z_m^n\). For \(i=0,1\), \(C_i\) has the law of \(B\) conditional on \(D=i\) if \(\Pr(D=i)>0\), and is arbitrary otherwise. Player \(t\) computes
\[
 U+x_t(C_1-C_0)+tC_0
 =\bigl(U+a(C_1-C_0)\bigr)+tC_D
 \quad\text{in }\mathbb Z_m^n.
\]
Conditional on \(a,D,C_0,C_1\), the vector in parentheses is uniform on \(\mathbb Z_m^n\). It is therefore independent of \(C_D\), which has the law of \(B\) and parity \(D\). Thus the three question strings and the target \((-1)^D\) have exactly the joint law of \(G_{m,p}^{\oplus n}\).

For each realization of the shared randomness, composing these maps with an \(n\)-copy strategy defines a one-copy strategy, with the same state in the entangled case. Its correlation with the target, averaged over the shared randomness, equals the original correlation. Taking absolute values and then suprema proves both inequalities.
\end{proof}

For the remainder of this subsection, let
\[
 \theta=\frac{\pi}{2m},\qquad \delta=\sin^2\theta.
\]

\begin{prop}\label{prop:biased}
For every odd \(m\ge3\), every \(0\le p\le1\) and \(j=1,2\),
\begin{equation}\label{eq:biased}
 \begin{aligned}
  \beta(G_{m,p}^{\oplus j})&=1-\frac{1-|1-2p|^j}{m},\\
  \q(G_{m,p}^{\oplus j})^2&=1-\delta+\delta(1-2p)^{2j}.
 \end{aligned}
\end{equation}
For \(0<p<1\),
\[
 \q(G_{m,p})^2<\q(G_{m,p}^{\oplus2})\le\q(G_{m,p}),
\]
with equality on the right if and only if \(p=1/2\).
\end{prop}

\begin{proof}
For \(p\in\{0,1\}\) the target is constant, so we may assume \(0<p<1\).

\emph{Classical bias.}
For each player, every question occurs twice among the \(2m\) clauses. Thus the product of the predicted signs is \(+1\) for any deterministic strategy, whereas the product of the targets is \(-1\). The loss probability is at least \(\min\{p,1-p\}/m\). Let \(f(t)=(-1)^{[t]_m}\), where \([t]_m\) is the representative of \(t\) in \(\{0,\ldots,m-1\}\). The answers \(f(x),f(y),1\) fail only at \((a,b)=(m-1,1)\), and \(f(x),-f(y-1),1\) fail only at \((a,b)=(0,0)\). Choosing the better strategy proves the one-copy formula.

For two copies, \(p_2=2p(1-p)\le1/2\), so by Lemma~\ref{lem:simulation},
\[
 \beta(G_{m,p}^{\oplus2})\le\beta(G_{m,p_2})=1-\frac{4p(1-p)}m.
\]
Primes distinguish the second draw. The answers \(f(x'-x),f(y'-y),1\) always win when \(b=b'\). When \(b\ne b'\), the difference \(x'-x\) is uniform on \(\mathbb Z_m\) and \(y'-y=(x'-x)+(b'-b)\). For either step \(b'-b=\pm1\), the two answers agree only when the step crosses the edge \(\{m-1,0\}\). Thus the conditional loss probability is \(1/m\), and the total loss probability is \(2p(1-p)/m\).

\emph{Lower bounds for the entangled bias.}
The players share a three-qubit GHZ state~\cite{ghsz}. For two copies, each player measures one qubit in an equatorial direction determined by the two local settings. The state and the observable at angle \(\alpha\) are
\[
 |\mathrm{GHZ}\rangle=\frac{|000\rangle+|111\rangle}{\sqrt2},
 \qquad
 M(\alpha)=
 \begin{pmatrix}0&e^{-\mathrm i\alpha}\\ e^{\mathrm i\alpha}&0\end{pmatrix}.
\]
Since \(M(\alpha)|0\rangle=e^{\mathrm i\alpha}|1\rangle\) and \(M(\alpha)|1\rangle=e^{-\mathrm i\alpha}|0\rangle\), the product of the three outcomes has expectation
\[
 \langle\mathrm{GHZ}|M(\alpha)\otimes M(\gamma)\otimes M(\zeta)|\mathrm{GHZ}\rangle
 =\cos(\alpha+\gamma+\zeta).
\]

The target is \((-1)^d\) for the parity bit \(d=b+b'-2bb'\). To express \(bb'\) in terms of the local questions, we take the second difference of \((a+tb)(a'+tb')\) at \(t=0,1,2\). The identities
\[
 y-x=b,\qquad y'-x'=b',\qquad xx'-2yy'+zz'=2bb'
 \qquad\text{in }\mathbb Z_m
\]
separate the parity bit into three local terms,
\[
 d\equiv(-x-x'-xx')+(y+y'+2yy')-zz'\pmod m .
\]
Since \(m\) is odd, \(\lambda=\pi-2\theta=\frac{2\pi}{m}\frac{m-1}{2}\) is an integer multiple of \(2\pi/m\). Thus the angles
\begin{equation}\label{eq:angles}
 \begin{aligned}
 \alpha(x,x')&=\theta-\lambda(x+x'+xx'),\\
 \gamma(y,y')&=\lambda(y+y'+2yy'),\\
 \zeta(z,z')&=-\lambda zz'
 \end{aligned}
\end{equation}
are well defined modulo \(2\pi\), and their sum is \(\theta+\lambda d\) modulo \(2\pi\). For \(m=3\) and the triples \((0,1,2)\) and \((2,0,1)\) from columns \(1\) and \(3\) of \eqref{eq:six}, the angles are \(5\pi/6,2\pi/3,2\pi/3\), respectively. Their sum is \(\pi/6\) modulo \(2\pi\).

For one copy we set \(x'=y'=z'=0\), so that \(d=b\). In either case, let \(\Phi=\alpha+\gamma+\zeta\) and \(s=(-1)^d\). With \(j\) the number of copies, we have \(s e^{\mathrm i\Phi}=e^{\mathrm i s\theta}\) and \(\E[s]=(1-2p)^j\). Hence
\begin{equation}\label{eq:phase}
 \E[s e^{\mathrm i\Phi}]=\cos\theta+\mathrm i(1-2p)^j\sin\theta .
\end{equation}
Subtracting the argument of this expectation from Alice's angle makes the bias equal to its modulus. The square of this modulus is the right-hand side of the second identity in \eqref{eq:biased}.

\emph{Upper bound for one copy.}
We extend the order of the columns in \eqref{eq:six} to all odd \(m\). We index each clause by the sampled pair \((a,b)\) and number positions modulo \(N=2m\). Then the clause \((a,0)\) occupies position \(2a\) and the clause \((a,1)\) occupies position \(1-2a\). For the player receiving \(a+tb\), where \(t=0,1,2\), the question at position \(2a\) also occurs at \(1-2(a-t)\). Equal questions are therefore paired by the reflection
\[
 j\longmapsto 1+2t-j\pmod{N}.
\]
This reflection reverses each of the intervals \(0,\ldots,2t+1\) and \(2t+2,\ldots,N-1\). Each interval has even length, and the corresponding word cancels from the middle. For \(m=3\) and \(t=2\) this is the cancellation of Charlie's word in Section~\ref{sec:decay}. The product of the targets is \((-1)^m=-1\), so the ordered clauses form a refutation.

By Section~\ref{sec:decay} we may take all observables to be self-adjoint unitaries. Let \(U_j\) be the tensor product of the three observables at position \(j\), multiplied by the target. The cancellations in each tensor factor imply \(U_0\cdots U_{N-1}=-I\). For the shared unit vector \(\psi\), let
\[
 v_0=\psi,\qquad v_j=U_0\cdots U_{j-1}\psi\quad(1\le j\le N).
\]
Then \(v_N=-v_0\), and unitarity of the common prefix implies
\(\langle v_j,v_{j+1}\rangle=\langle\psi,U_j\psi\rangle\).

Let \(v=(v_0,v_2,\ldots,v_{2m-2})\), \(w=(v_1,v_3,\ldots,v_{2m-1})\), and let \(S\) be the unitary shift
\[
 S(\xi_0,\ldots,\xi_{m-1})=(\xi_1,\ldots,\xi_{m-1},-\xi_0).
\]
Each even position has probability \((1-p)/m\) and each odd position has probability \(p/m\). Since \(\|v\|=\|w\|=\sqrt m\), the absolute bias is
\[
 \frac1m\bigl|\operatorname{Re}\langle w,((1-p)I+pS)v\rangle\bigr|
 \le \|(1-p)I+pS\|.
\]
As \(S^m=-I\), every eigenvalue of \(S\) has real part at most \(\cos(\pi/m)\). Thus
\[
 \q(G_{m,p})^2\le (1-p)^2+p^2+2p(1-p)\cos\frac{\pi}{m}.
\]
Since \(\cos(\pi/m)=\cos(2\theta)=1-2\delta\),
\begin{align*}
 (1-p)^2+p^2+2p(1-p)(1-2\delta)
 &=1-4\delta p(1-p)\\
 &=1-\delta+\delta(1-4p+4p^2)\\
 &=1-\delta+\delta(1-2p)^2.
\end{align*}

\emph{Upper bound for repeated games.}
Let \(u=1-2p\). By Lemma~\ref{lem:simulation} and the one-copy formula, for every \(n\ge1\),
\[
 \q(G_{m,p}^{\oplus n})^2\le\q(G_{m,p_n})^2
 =1-\delta+\delta u^{2n}.
\]
For \(n=2\) this matches the lower bound, proving \eqref{eq:biased}. Finally,
\begin{align*}
 \q(G_{m,p}^{\oplus2})^2-\q(G_{m,p})^4
 &=\delta(1-\delta)(1-u^2)^2,\\
 \q(G_{m,p})^2-\q(G_{m,p}^{\oplus2})^2
 &=\delta u^2(1-u^2).
\end{align*}
The assertions follow since \(0<\delta<1\) and \(|u|<1\).
\end{proof}

For \(0<p<1\) with \(p\ne1/2\) and \(n\ge3\), we also have \(\q(G_{m,p}^{\oplus n})<\q(G_{m,p}^{\oplus2})\), since \((1-2p)^{2n}<(1-2p)^4\).

We now return to the uniform game \(G_m=G_{m,1/2}\) and set \(q_n=\q(G_m^{\oplus n})\). To bound \(q_n\) from above, we glue over Bob as in Section~\ref{sec:gluing} and relabel Alice's question as \(x+1\). Conditional on \(y\), the bit \(b\) is uniform and
\[
 (x+1,z)=(y+1-b,y+b),\qquad s=(-1)^b.
\]
Thus the glued game samples an edge \(\{y,y+1\}\) of the cycle uniformly and orders its endpoints twice independently. Let \(T\) be the transition matrix of the simple random walk on the cycle, with \(T_{uv}=1/2\) for \(v=u\pm1\) and zero otherwise. The first ordered pair \((u,v)\) has probability \(T_{uv}/m\). Conditional on this pair, the questions and target are
\[
 ((u,v,u,v),+1)\qquad\text{or}\qquad ((u,v,v,u),-1)
\]
with equal probability.

For a complex \(m\times m\) matrix \(M\), with \(e_u\) denoting the coordinate vectors, let
\[
 \begin{aligned}
 \mathcal D(M)&=\frac1m\sum_{u,v}M_{uv}\,e_u\otimes e_v\otimes e_u\otimes e_v,\\
 \mathcal O(M)&=\frac1m\sum_{u,v}M_{uv}\,e_u\otimes e_v\otimes e_v\otimes e_u.
 \end{aligned}
\]
The tensor of the glued game is therefore
\[
 H=\tfrac12\bigl(\mathcal D(T)-\mathcal O(T)\bigr).
\]
For a finite set \(X\), let \(\mx{X}\) denote \(\ell_1^X\) with its maximal operator space structure. By maximality~\cite[Eq.~(3.4)]{pisier}, every linear map \(u\colon\mx{X}\to M_d(\mathbb C)\) satisfies \(\|u\|_{\mathrm{cb}}=\|u\|=\max_{x\in X}\|u(e_x)\|\). For \(K\in\mx{X}^{\otimes 4}\), the four-factor version of the matrix formula for the minimal tensor norm~\cite{pv} is
\begin{equation}\label{eq:norm}
 \|K\|_{\min}=\sup_{A,B,C,D}
 \left\|\sum_{i,j,k,l\in X} K_{ijkl}\,
 A_i\otimes B_j\otimes C_k\otimes D_l\right\|.
\end{equation}
The supremum is over four families of contractions on arbitrary finite-dimensional Hilbert spaces, one space per player. In the \(n\)-fold direct sum, grouping the factors by player means that
\[
 (H^{\otimes n})_{\mathbf i,\mathbf j,\mathbf k,\mathbf l}
   =\prod_{a=1}^n H_{i_a j_a k_a l_a},
 \qquad \mathbf i,\mathbf j,\mathbf k,\mathbf l\in\mathbb Z_m^n.
\]
Since the observables in \eqref{eq:bias} are admissible in \eqref{eq:norm} for \(X=\mathbb Z_m^n\), the entangled bias of the \(n\)-fold XOR repetition of the glued game is bounded by \(\|H^{\otimes n}\|_{\min}\). Hence by Lemma~\ref{lem:glue},
\begin{equation}\label{eq:four}
 q_n^2\le\|H^{\otimes n}\|_{\min}.
\end{equation}
The equal indices in \(\mathcal D(M)\) pair the first player with the third and the second with the fourth. In \(\mathcal O(M)\) the roles of the last two players are interchanged. The pairing may vary across coordinates, and each measurement may depend on the entire question string. For an \(r\times r\) matrix \(M\), \(\|M\|\) denotes its operator norm on \(\ell_2^r\).

\begin{lem}\label{lem:pairings}
For every complex \(m\times m\) matrix \(M\) and every \(n\ge1\),
\begin{equation}\label{eq:mixed}
 \begin{aligned}
 \left\|\left[\tfrac12\bigl(\mathcal D(M)-\mathcal O(T)\bigr)\right]^{\otimes n}\right\|_{\min}
 &\le\left(\frac{1+\|M\|}{2}\right)^n,\\
 \left\|\left[\tfrac12\bigl(\mathcal D(T)-\mathcal O(M)\bigr)\right]^{\otimes n}\right\|_{\min}
 &\le\left(\frac{1+\|M\|}{2}\right)^n.
 \end{aligned}
\end{equation}
\end{lem}

\begin{proof}
For any complex \(r\times r\) matrix \(M\) and two families of contractions \(A_u,B_v\) acting on their respective Hilbert spaces,
\begin{equation}\label{eq:group}
 \left\|\frac1r\sum_{u,v}M_{uv} A_u\otimes B_v\right\|
 \le\|M\|_{\ell_2^r\to\ell_2^r}.
\end{equation}
Indeed, let \(R\) be the block row with entries \(r^{-1/2}(A_u\otimes I)\) and \(C\) the block column with entries \(r^{-1/2}(I\otimes B_v)\). The operator on the left is \(R(M\otimes I)C\). Both outer factors are contractions since
\[
 RR^*=\frac1r\sum_u(A_uA_u^*\otimes I)\le I,\qquad
 C^*C=\frac1r\sum_v(I\otimes B_v^*B_v)\le I.
\]

For \(k\) coordinates of type \(\mathcal D(M)\), the paired operators in \eqref{eq:group} are \(A_{\mathbf u}\otimes C_{\mathbf u}\) and \(B_{\mathbf v}\otimes D_{\mathbf v}\), where \(A,B,C,D\) are the four families in \eqref{eq:norm}. With \(r=m^k\) and the matrix \(M^{\otimes k}\), the bound is \(\|M\|^k\). The same bound holds for \(\mathcal O(M)\) with the last two families interchanged.

To handle both pairings in a single tensor power, we use that the coefficients of \(\mathcal O(T)\) form a probability distribution. In the expansion of
\(\big[\tfrac12(\mathcal D(M)-\mathcal O(T))\big]^{\otimes n}\),
let \(S\subseteq\{1,\ldots,n\}\) index the coordinates of type \(\mathcal D(M)\). Once the labels outside \(S\) are fixed, each player still has a family of contractions indexed by the remaining \(|S|\) labels. No factorization of a player's operators across coordinates is required. Applying \eqref{eq:group} to the paired operators on \(S\) bounds the norm by \(\|M\|^{|S|}\), with bound one when \(S=\varnothing\). Averaging over the fixed labels and applying the triangle inequality bounds the first norm in \eqref{eq:mixed} by
\[
 2^{-n}\sum_{S\subseteq\{1,\ldots,n\}}\|M\|^{|S|}
 =\left(\frac{1+\|M\|}{2}\right)^n.
\]
Interchanging players \(3\) and \(4\) preserves the norm and maps the first tensor in \eqref{eq:mixed} to \((-1)^n\) times the second. This proves the second inequality.
\end{proof}

Since \(T\) is symmetric and stochastic, \(\|T\|=1\). Thus substituting \(M=T\) in \eqref{eq:mixed} only bounds \(\|H^{\otimes n}\|_{\min}\) by one. We improve this estimate by shifting the spectrum of \(T\) and interpolating between the two bounds.

\begin{lem}\label{lem:interpolation}
For every \(n\ge1\),
\begin{equation}\label{eq:upper}
 \|H^{\otimes n}\|_{\min}\le\left[\left(1-\frac{\delta}{2}\right)\exp(\delta^2)\right]^n.
\end{equation}
\end{lem}

\begin{proof}
The two pairings agree on the diagonal,
\[
 J=\mathcal D(I)=\mathcal O(I)=\frac1m\sum_u e_u^{\otimes4}.
\]
Consequently the same analytic family has two representations,
\begin{equation}\label{eq:strip}
 \begin{aligned}
 H(w)=H-\tfrac w2 J
 &=\tfrac12\bigl(\mathcal D(T-wI)-\mathcal O(T)\bigr)\\
 &=\tfrac12\bigl(\mathcal D(T)-\mathcal O(T+wI)\bigr).
 \end{aligned}
\end{equation}
We use the first representation on the right boundary of a strip and the second on the left. The opposite signs of \(w\) in the two matrices allow the same real shift on both boundaries.

The Fourier modes on \(\mathbb Z_m\) diagonalize \(T\), with eigenvalues \(\cos(2\pi j/m)\), \(0\le j<m\). Since \(m\) is odd, the extreme eigenvalues are \(-\cos(\pi/m)\) and \(1\). The midpoint and half-length of this interval are
\[
 \delta=\frac{1-\cos(\pi/m)}2,\qquad h=1-\delta=\cos^2\theta.
\]
On the lines \(w=\delta+\mathrm i t\) and \(w=-\delta+\mathrm i t\), the shifted matrices in the respective representations of \eqref{eq:strip} are \(T-(\delta+\mathrm i t)I\) and \(T-(\delta-\mathrm i t)I\). Both have norm at most \(\sqrt{h^2+t^2}\). Hence by Lemma~\ref{lem:pairings},
\[
 \bigl\|H(\pm\delta+\mathrm it)^{\otimes n}\bigr\|_{\min}
 \le\left(\frac{1+\sqrt{h^2+t^2}}2\right)^n .
\]

For fixed families of contractions in \eqref{eq:norm}, let \(F(w)\) be the operator in that formula for \(K=H(w)^{\otimes n}\). For any two unit vectors \(\xi,\eta\), the function \(f(w)=\langle\xi,F(w)\eta\rangle\) is a polynomial of degree at most \(n\). To control growth along the vertical lines we use
\[
 \frac{1+\sqrt{h^2+t^2}}2
 \le\frac{1+h}{2}+\frac{t^2}{4h}
 \le\frac{1+h}{2}\exp(t^2),
\]
where the last inequality follows from \(h=\cos^2\theta\ge3/4\). On either boundary, \(|\exp(nw^2)|=\exp(n(\delta^2-t^2))\). Thus \(\exp(nw^2)f(w)\) has modulus at most
\(\bigl[(1+h)\exp(\delta^2)/2\bigr]^n\) there. Since \(f\) is a polynomial, the product tends uniformly to zero as \(|\operatorname{Im}w|\to\infty\) in \(|\operatorname{Re}w|\le\delta\). The maximum modulus principle on expanding rectangles bounds \(|f(0)|\) by the same constant. Taking the supremum over the vectors and contractions at \(w=0\) proves \eqref{eq:upper}, since \(H(0)=H\) and \((1+h)/2=1-\delta/2\).
\end{proof}

\begin{thm}\label{thm:reflection}
Let \(m\ge3\) be an odd integer. In the three-player XOR game \(G_m\), the referee draws \(a\in\mathbb Z_m\) and \(b\in\{0,1\}\) independently and uniformly. The three players receive \(a,a+b,a+2b\) in \(\mathbb Z_m\), respectively, and the target is \((-1)^b\). Then
\[
 \q(G_m^{\oplus2})=\q(G_m)=\cos\frac{\pi}{2m}.
\]
For every \(n\ge1\), the players can attain bias \(\cos^{\lceil n/2\rceil}(\pi/(2m))\) in \(G_m^{\oplus n}\) using a single three-qubit GHZ state. The exponential rate of this strategy is optimal to first order in \(m^{-2}\). More precisely, as \(m\to\infty\) through odd integers,
\[
 \rho(G_m)=\sqrt{\cos\frac{\pi}{2m}}+O(m^{-4})
          =1-\frac{\pi^2}{16m^2}+O(m^{-4}).
\]
\end{thm}

\begin{proof}
By Proposition~\ref{prop:biased} with \(p=1/2\), \(q_1=q_2=\cos\theta\).

We divide the \(n\) copies into \(r=\lceil n/2\rceil\) blocks of size two, except for a final singleton when \(n\) is odd. For block \(j\), let \(s_j\) be its target sign and \(\Phi_j\) the sum of the three angles in \eqref{eq:angles}, with the primed settings set to zero for a singleton. By \eqref{eq:phase}, \(\E[s_j e^{\mathrm i\Phi_j}]=\cos\theta\).

The players share a single three-qubit GHZ state. Each player sums the local angles over all blocks and measures one qubit at the resulting angle. The conditional expectation of the product of the answers is \(\cos(\sum_{j=1}^r\Phi_j)\). By independence of the blocks,
\begin{equation}\label{eq:pairs}
 q_n\ge
 \operatorname{Re}\E\left[\prod_{j=1}^r \bigl(s_j e^{\mathrm i\Phi_j}\bigr)\right]
 =\operatorname{Re}\prod_{j=1}^r\E\left[s_j e^{\mathrm i\Phi_j}\right]
 =(\cos\theta)^r.
\end{equation}
This strategy has the same bias as independent play on the blocks and hence exponential rate \(\sqrt{\cos\theta}\).

For the upper bound we apply Lemma~\ref{lem:interpolation} in \eqref{eq:four}, take \(2n\)-th roots and use \eqref{eq:rate}. Thus
\[
 (1-\delta)^{1/4}=\sqrt{q_2}\le\rho(G_m)\le
 \sqrt{1-\delta/2}\exp(\delta^2/2).
\]
Both endpoints equal \(1-\delta/4+O(\delta^2)\) as \(\delta\to0\). The expansion for \(\rho(G_m)\) follows since \(\delta=\pi^2/(4m^2)+O(m^{-4})\).
\end{proof}

For a finite XOR game \(G\) with at least one player, let
\[
 \rho_{\mathrm{cl}}(G)=\lim_{n\to\infty}\beta(G^{\oplus n})^{1/n}.
\]
The argument for \eqref{eq:rate} applies to the classical bias as well, and \(\rho_{\mathrm{cl}}(G)\le\rho(G)\).

\begin{cor}\label{cor:classical}
For every odd \(m\ge3\),
\[
 \beta(G_m)=\beta(G_m^{\oplus2})=1-\frac1m,\qquad
 \sqrt{1-\frac1m}<\sqrt{\cos\frac{\pi}{2m}}\le\rho_{\mathrm{cl}}(G_m)\le\rho(G_m).
\]
In particular, as \(m\to\infty\) through odd integers,
\[
 1-\rho_{\mathrm{cl}}(G_m)=\frac{\pi^2}{16m^2}+O(m^{-4}),\qquad
 \rho(G_m)-\rho_{\mathrm{cl}}(G_m)=O(m^{-4}).
\]
\end{cor}

\begin{proof}
The classical biases follow from Proposition~\ref{prop:biased} at \(p=1/2\). Strict concavity of the cosine on \([0,\pi/2]\) implies \(1-1/m<\cos\theta\). The strategy attaining the lower bound in \eqref{eq:pairs} uses a GHZ state, which is a Schmidt state. Hence by Briët, Buhrman, Lee and Vidick~\cite[Theorem~1]{bblv},
\[
 (\cos\theta)^{\lceil n/2\rceil}\le C\,\beta(G_m^{\oplus n})
\]
for a constant \(C\) independent of \(m\) and \(n\). Taking \(n\)-th roots and letting \(n\to\infty\) proves the lower bound on \(\rho_{\mathrm{cl}}(G_m)\). The asymptotic estimates follow from Theorem~\ref{thm:reflection}.
\end{proof}

Independent repetitions of an optimal classical two-copy strategy therefore have rate \(\sqrt{1-1/m}\), strictly below \(\rho_{\mathrm{cl}}(G_m)\) for every odd \(m\ge3\). For the entangled bias, the corresponding rate \(\sqrt{\cos\theta}\) is attainable with one GHZ state and differs from \(\rho(G_m)\) by only \(O(m^{-4})\).

By Theorem~\ref{thm:reflection} and Corollary~\ref{cor:classical}, the optimal quantum and classical winning probabilities in the Bell experiment \eqref{eq:six} are \((2+\sqrt3)/4\) and \(5/6\), respectively. In \(G_3^{\oplus2}\), independent optimal measurements and the joint measurements in \eqref{eq:angles} attain the respective winning probabilities
\[
 \frac{1+\q(G_3)^2}{2}=\frac78,\qquad
 \frac{1+\q(G_3^{\oplus2})}{2}=\frac{2+\sqrt3}{4}.
\]
The joint strategy uses one shared GHZ state and one measurement per player.

\medskip
\noindent\textbf{AI Use Statement.} We acknowledge the use of OpenAI's ChatGPT to assist in exploring mathematical ideas for this paper, particularly in Lemma~\ref{lem:interpolation}. All mathematical arguments have been independently verified and, where necessary, revised by the authors, who take full responsibility for the content and correctness of the final manuscript.

\smallskip
\noindent
\begin{tabular}{@{}l@{}}
Yafei Zhao\\
Department of Mathematics\\
Zhejiang International Studies University\\
Hangzhou 310023, China\\
E-mail address: \href{mailto:yfzhao@zisu.edu.cn}{yfzhao@zisu.edu.cn}\\[1.2ex]
Yuanyi Wang\\
School of Basic Education\\
College of Science \& Technology Ningbo University\\
Ningbo 315300, China\\
E-mail address: \href{mailto:wangyuanyi@nbu.edu.cn}{wangyuanyi@nbu.edu.cn}\\[1.2ex]
Minyi Huang\\
Department of Mathematical Sciences\\
Zhejiang Sci-Tech University\\
Hangzhou 310018, China\\
E-mail address: \href{mailto:hmyzd2011@126.com}{hmyzd2011@126.com}\\
Corresponding author.
\end{tabular}

\end{document}